\DocumentMetadata{
  pdfstandard = A-1b,     %
  pdfversion  = 1.4,      %
  lang        = en-US
}
\documentclass[graybox]{SNmult}

\usepackage{hyperref}
\hypersetup{
  pdftitle={Assessing and Tracing PFAS Contamination in Water and Agricultural Resources: the SAWGraph},
  pdfauthor={Hahmann, Torsten; Stephen, Shirly; Schweikert, Katrina; Kedrowski, David; Barua, Adrita; Lashkari, Prayas; Zhang, Yinglun; Ghaznavi, Moavenzadeh_Sonia; Niane, Hassimiou; Phillips, Kendall; Apul, Onur; Hettiarachchi, Ganga; Hitzler, Pascal; McGinty, Hande; Palani, Hari; Kilaru, Vasu; Williams, Antony},
  pdfsubject={SAWGraph as an Open Knowledge Network of Interconnected Knowledge Graphs for Supporting PFAS Decision Making},
  pdfkeywords={PFAS, contamination, fate and transport, environmental monitoring, geospatial knowledge graph, data integration, ontology, GeoAI, SPARQL},
  unicode=true            %
}

\usepackage{type1cm}        %
\usepackage{makeidx}         %
\usepackage{graphicx}        %
\usepackage{multicol}        %
\usepackage[bottom]{footmisc}%
\usepackage{etoolbox}

\usepackage{newtxtext}       %
\usepackage[varvw]{newtxmath}       %

\usepackage[table,xcdraw]{xcolor}
\usepackage[normalem]{ulem}
\useunder{\uline}{\ul}{}
\usepackage{lscape}
\usepackage{tabularx}
\usepackage{multirow}
\usepackage{enumitem}

\makeindex             %

\begin{document}
\title*{Assessing and Tracing PFAS Contamination in Water and Agricultural Resources: the SAWGraph}
\titlerunning{SAWGraph} 
\author{Torsten Hahmann\orcidID{0000-0002-5331-5052}\thanks{Corresponding author \& project PI, email: torsten.hahmann@maine.edu}, Shirly Stephen\orcidID{0000-0003-3547-8058}\thanks{Joint second authors, who contributed equally to the design and development and helped lead the manuscript preparation.}, Katrina Schweikert\orcidID{0000-0003-3271-6700}$^{\dag}$, David Kedrowski\orcidID{0000-0002-9070-3169}$^{\dag}$, Adrita Barua\orcidID{0000-0002-3287-7443}\thanks{Student authors who contributed to the design and development of the OKN and its tools and also assisted with manuscript preparation, ordered alphabetically.}, Prayas Lashkari\orcidID{0009-0002-0917-0885}$^\ddag$, Yinglun Zhang\orcidID{0009-0000-4067-506X}$^\ddag$, Sonia Moavenzadeh Ghaznavi\orcidID{0009-0004-4531-5126}\thanks{Student authors who contributed to the design and development of the OKN and its tools, ordered alphabetically.}, Hassimiou Niane\orcidID{0009-0005-7108-041X}$^\S$, Kendall Phillips\orcidID{0009-0004-8591-537X}$^\S$, Onur Apul\orcidID{0000-0002-2964-8279}\thanks{Project co-PIs.}, Ganga Hettiarachchi\orcidID{0000-0002-6669-2885}$^\P$, Pascal Hitzler\orcidID{0000-0001-6192-3472}$^\P$,  Hande McGinty\orcidID{0000-0002-9025-5538}$^\P$,  Hari Palani\orcidID{0000-0002-3140-6359}$^\P$, Vasu Kilaru\orcidID{0000-0003-4414-2978}, Antony Williams\orcidID{0000-0002-2668-4821}}
\authorrunning{Hahmann et al.}
\institute{Torsten Hahmann, Shirly Stephen, Katrina Schweikert, David Kedrowski, Sonia Moavenzadeh Ghaznavi, Hassimiou Niane, Kendall Phillips \at University of Maine, Orono, ME, USA 
\and Adrita Barua, Yinglun Zhang, Ganga Hettiarachchi, Pascal Hitzler, Hande McGinty \at Kansas State University, Manhattan, KS, USA
\and Prayas Lashkari, Hari Palani \at Roux Institute at Northeastern University, Portland, ME, USA
\and Onur Apul \at University of Maine, Orono, ME, USA and Pennsylvania State University, University Park, PA, USA
\and Vasu Kilaru, Antony Williams \at Office of Research and Development, U.S. Environmental Protection Agency
}
\maketitle

\abstract{Per- and polyfluoroalkyl substances (PFAS) are a class of environmental contaminants that pose significant risks to human health, ecosystems and agricultural systems. This chapter presents an overview of the Safe Agricultural Products and Water Graph (SAWGraph), an open knowledge network that integrates environmental monitoring data about PFAS with diverse contextual datasets related to industrial activities, hydrology, agriculture, and chemical classification to overcome data integration challenges and facilitate more comprehensive and timely monitoring, tracing and risk identification concerning environmental, water, and food contamination by PFAS or other contaminants. We outline SAWGraph's design, its key datasets and ontologies and illustrate how it supports stakeholder-derived use cases as well as a wider set of cross-domain analytical capabilities enabled by its integrated knowledge graph architecture.
\keywords{PFAS $\cdot$ contamination $\cdot$ fate and transport $\cdot$ environmental monitoring $\cdot$ geospatial knowledge graph $\cdot$ data integration $\cdot$ ontology $\cdot$ GeoAI $\cdot$ SPARQL}}

\section{Introduction}
\label{sec:Intro}
This chapter introduces the Safe Agricultural Products and Water Graph (SAWGraph), a knowledge network designed to support the integration and analysis of heterogeneous data related to per- and polyfluoroalkyl substances (PFAS) contamination in the environment. SAWGraph provides a data-centric framework that semantically and spatially links environmental observational data with hydrological, agricultural, and infrastructure information to form a federated network of knowledge graphs. This integration enables comprehensive contamination analysis within a unified system, supporting the monitoring and tracing of PFAS contamination across environmental, water, and food systems, and helping identify water supplies, food systems, and communities at risk.

SAWGraph is developed as part of the broader ecosystem of interoperable knowledge graphs within the Prototype Open Knowledge Network (Proto-OKN)\footnote{\url{https://www.proto-okn.net/}}, an initiative to connect heterogeneous scientific datasets into a network of semantically interoperable knowledge graphs. The overarching goal of Proto-OKN is to support cross-domain data integration, discovery, and analysis by establishing shared semantic frameworks that allow independently developed datasets and knowledge graphs to interoperate. Within this context, SAWGraph represents a set of linked domain-focused graphs that address key needs related to PFAS contamination, while contributing reusable graphs of domain knowledge to the larger network of linked environmental and geospatial knowledge graphs.

The remainder of this chapter is organized as follows: Section~\ref{sec:2} provides motivation for addressing PFAS contamination and outlines three use cases identified in conjunction with government stakeholders and other domain experts; Section~\ref{sec:Design} summarizes the process and materials used to design and operationalize SAWGraph in collaboration with the domain experts; Section~\ref{sec:Architecture} describes the six individual graphs that comprise SAWGraph; Section~\ref{sec:Use} introduces tools for interacting with SAWGraph; and Section~\ref{sec:action} provides specific examples of how SAWGraph supports the motivating use cases as well as broader uses by researchers and decision makers.

\section{Motivation and Guiding Use Cases}\label{sec:2}
\vspace{-8pt}

\begin{figure}[t]
    \centering
    \includegraphics[alt={Illustration showing the environmental fate and transport of PFAS. The figure shows movement from primary sources (e.g., industrial facilities and firefighting foam) through air, surface water, groundwater, wastewater systems, soils, agriculture, wildlife, drinking water treatment, landfills, and secondary contamination in the environment. Ultimately, this leads to human and ecological exposure via water and food.},width=1\linewidth]{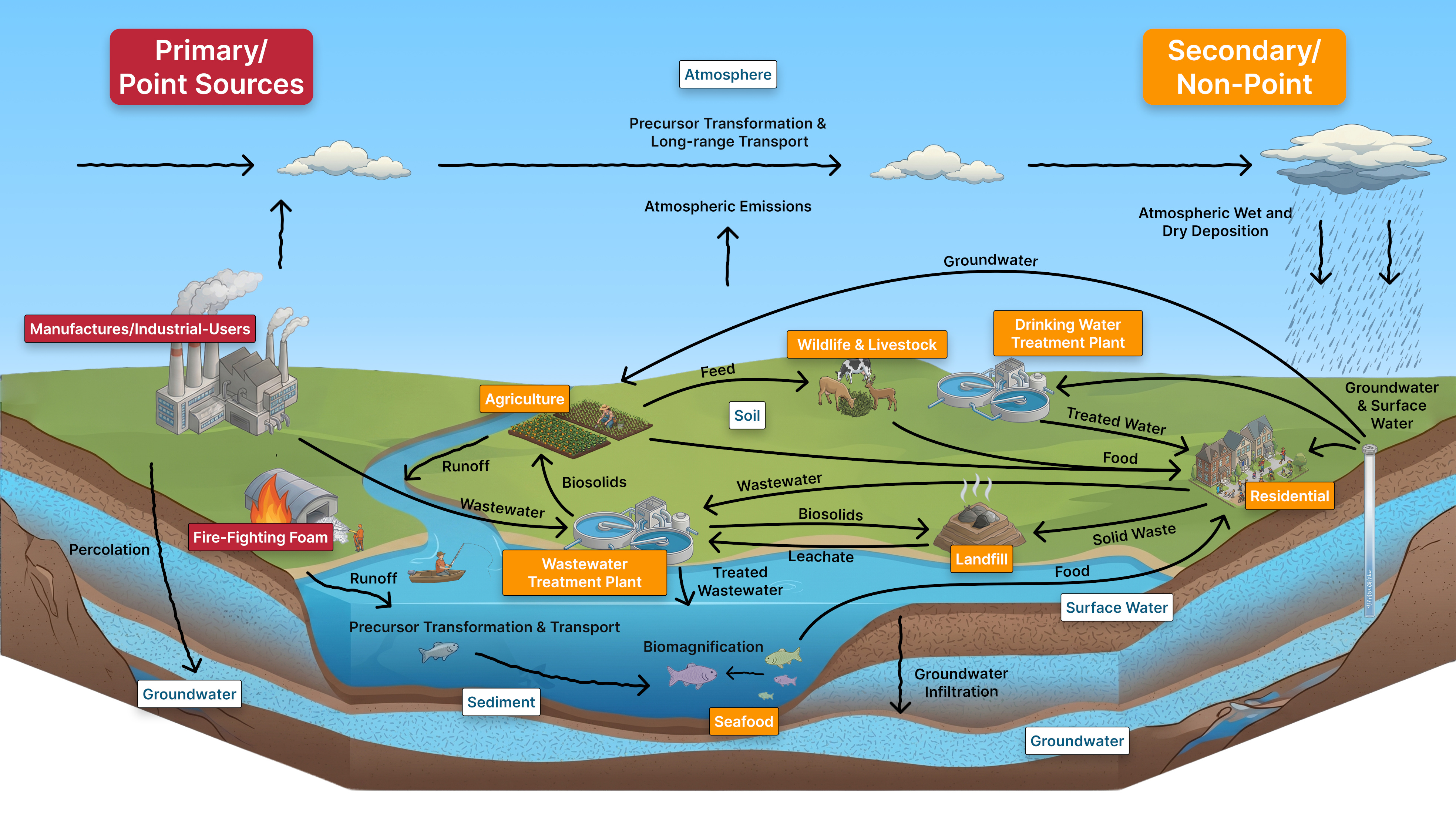}
    \caption{Illustration of common sources of PFAS contamination in the environment (water and agricultural resources), and environmental fate and transport pathways.}
    \label{fig:PFAS}
\end{figure}

PFAS are a large class of synthetic chemicals known for their water- and oil-repellent properties, with widespread use in industrial applications and consumer products such as nonstick cookware, food packaging, firefighting foams, textiles, and stain-resistant coatings. Many PFAS are now associated with adverse health effects \cite{fenton2021per, de2021pfas, pelch2019pfas}, and their resistance to degradation leads to long-term persistence in the environment \cite{zhang2021stability}, earning them the ``forever chemicals'' moniker.
As Figure~\ref{fig:PFAS} illustrates, PFAS contamination is driven by both primary emissions from point sources and secondary releases and transport pathways that mobilize PFAS throughout the environment, including industrial discharges, runoff, wastewater treatment, solid waste management systems, land application of biosolids derived from sewage sludge \cite{helmer2022per, hepburn2019contamination}, and atmospheric transport. Once released, PFAS can migrate through hydrological systems, infiltrate groundwater, accumulate in soils and sediments \cite{kim2007perfluorinated, o2022distribution}, and enter and biomagnify in food systems via crops, livestock, wildlife, and seafood \cite{de2021pfas, hepburn2019contamination, costello2024sources}. These interconnected pathways couple hydrological, ecological, agricultural and human systems, making PFAS contamination a fundamentally complex cross-domain problem.

Local, state, and federal agencies responsible for monitoring and responding to PFAS contamination are charged with a range of complex tasks, such as determining where contamination has occurred, who or what may be affected, and what sources may be responsible. 
Addressing these tasks requires integrating heterogeneous observational data from water, soil, and tissue samples with other relevant knowledge about potential sources, water and food systems, and their connectivity. 
These analytical needs motivated the development of SAWGraph. 
A set of representative use cases and accompanying analytical questions, known as \emph{competency questions} \cite{gruninger1995methodology}, were collected through a multi-stage stakeholder engagement process. Three of the most important use cases guided the development:
(1) understanding monitoring results and testing coverage, (2) assessing and mapping impacts and risks, and (3) tracing potential contamination sources. We describe these now in more detail.

\textbf{Use Case 1: Understanding Monitoring Results and Coverage.} %
PFAS monitoring data are collected by multiple agencies and programs, resulting in datasets that are fragmented across jurisdictions and uneven in spatial and temporal coverage, which makes it difficult and time-consuming for analysts to determine where and when samples have been collected, what concentrations have been observed, and where significant monitoring gaps remain. 
Supporting this use case requires linking monitoring observations with spatial context, including about watersheds and land use.
By linking sampling locations to features such as rivers, wells, industrial facilities, wastewater treatment plants, landfills, and biosolids application areas, analysts can explore contamination patterns, identify less-tested regions and features, and prioritize future sampling efforts, particularly in areas that share characteristics with known contaminated sites.

\textbf{Use Case 2: Assessing and Mapping Impacts and Risks.} %
Once PFAS contamination is detected, agencies must evaluate how impacts may vary across regions, systems, and sectors. This includes understanding how contamination intersects with jurisdictional boundaries, drinking water infrastructure, and agricultural production. 
Supporting this use case involves connecting contamination observations with surface and subsurface water supplies and wells, cropland distribution, and administrative regions and their characteristics. 
These connections enable analysts to identify which drinking water sources may be disproportionately affected, how impacts differ across jurisdictions, and which crops or agricultural products may be at higher risk based on where they are produced. By situating contamination within these spatial and sectoral contexts, analysts can better target monitoring, communication, and mitigation efforts.

\textbf{Use Case 3: Tracing Potential Contamination Sources.} %
PFAS have uses across a wide range of industrial and commercial activities, including the manufacturing of chemicals, plastics, paints and coatings, paper, textiles and semiconductors, as well as in firefighting operations at training facilities and airports. They are also accumulated and redistributed through waste management systems such as landfills and wastewater treatment plants. 
When PFAS are detected in environmental samples such as groundwater, surface water, or soil, analysts often need to investigate whether nearby facilities may be significant contributors. This requires examining environmental pathways linking sample locations to upstream catchments or nearby sources and accumulators.
By connecting contamination observations to hydrological networks, analysts can generate hypotheses that trace observations to candidate sources for further investigation.

\section{Design and Development of SAWGraph}\label{sec:Design}
\vspace{-8pt}

The motivating use cases scoped and guided the design of SAWGraph. The overall development process was highly iterative and stakeholder-driven, involving an interdisciplinary group of experts in areas as varied as chemistry, soil science, agriculture, hydrology, geology, and environmental science and potential end users from environmental agencies, research institutions, and regulatory bodies.
Federal partners included the U.S.\ Environmental Protection Agency (EPA) together with scientists from the U.S.\ Geological Survey (USGS), U.S.\ Department of Agriculture (USDA), and the U.S.\ Food and Drug Administration (FDA). State-level participants from Maine, New Hampshire, California, Illinois, Colorado, and Kansas as well as the Environmental Council of the States (ECOS) represented jurisdictions that differed in both the maturity of their PFAS investigative efforts and in their regulatory and investigative priorities. 
These stakeholders shaped SAWGraph throughout its development. Their input informed the three motivating use cases, the selection and prioritization of datasets, the design of the semantic model, the development of user interfaces, and the evaluation of analytical results and visualizations.
Although many of the stakeholders' core needs are already reflected in the three use cases, there is much broader utility as discussed in Section~\ref{sec:action}.

\vspace{-10pt}
\subsection{Competency Questions and Requirements}\label{sec:Reqs}
\vspace{-8pt}

To translate stakeholder needs into concrete system requirements, the motivating use cases were refined by gathering and organizing more than 100 types of questions that span a wide range of analytical tasks. These \emph{competency questions} \cite{gruninger1995methodology} serve as a bridge between stakeholder requirements and system design by capturing the types of questions that SAWGraph must be able to answer. They guided the scope of the project, informed the selection and prioritization of datasets, and shaped the development of the semantic model and graph architecture. Examples of these competency questions are included in Section~\ref{sec:action}.

Analysis of the competency questions revealed several key requirements. First, as elaborated in \ref{sec:Data}, SAWGraph must integrate data across six thematic areas to support the interpretation of contamination observations within their environmental, hydrologic, agricultural, and societal contexts.
Second, the system must remain highly flexible and extensible in order to accommodate new datasets, domains, and analytical needs. This requirement motivated the modular architecture described in Section~\ref{sec:architecture}, which supports continued expansion and evolution. 
Third, an integrated semantic model (Section~\ref{sec:Ontologies}) is needed to allow users to query common entities and relationships across heterogeneous datasets using consistent terminology. Given the multi-source nature of the  data, the model must, in addition, maintain the unique information each source provides together with clear provenance so that users can trace derived insights to the original data that supports it.    
Finally, many analytical tasks, especially those related to contaminant tracing, require querying and reasoning support for spatial relationships such as  proximity, containment, and upstream-downstream connectivity (see Section~\ref{sec:Graph}). 

\vspace{-10pt}
\subsection{Data Needs}\label{sec:Data}
\vspace{-8pt}

Six broad thematic data needs emerged from the competency questions: 
\begin{itemize}
    \item Environmental monitoring of PFAS: samples, observations, and release reports
    \item Facilities: commercial and institutional sites organized by industry
    \item Hydrology: lakes, streams, wells, aquifers, and drinking water systems
    \item Spatial reference data: administrative boundaries (such as states, counties, and townships) and a discrete global grid system
    \item Agricultural data: cropland use and soil properties
    \item Chemical informatics: classification of different PFAS
\end{itemize}

The diversity of data themes motivated the use of a knowledge graph architecture capable of integrating heterogeneous datasets while preserving their provenance and semantic relationships.
Such integration is particularly acute because relevant datasets are distributed across a fragmented landscape shaped by administrative and regulatory boundaries. 

PFAS monitoring data, for example, are distributed across multiple federal and state agencies, each with its own data collection and reporting practices and formats. Federal datasets include ambient environmental testing from USGS and EPA (e.g., the Water Quality Portal \cite{wqp}) and drinking water monitoring data collected through EPA’s Unregulated Contaminant Monitoring Rule (UCMR) program \cite{ucmr}. However, many states collect more comprehensive PFAS monitoring datasets through state environmental, agricultural and public health agencies. SAWGraph demonstrates the integration of such resources through a pilot incorporation of data from Maine's Environmental and Geographic Analysis Database (EGAD) \cite{egad}. 

Hydrologic data exhibit similar fragmentation. Although national datasets describing surface hydrography and flow networks are available from USGS \cite{nhdplusv2}, information about wells, aquifers, and other groundwater resources is typically maintained at the state level. 
Accordingly, SAWGraph supplements federal hydrographic datasets with pilot integrations of well and aquifer datasets from Maine and Illinois. Integrating additional state-level datasets remains an area of ongoing work.

Together, these examples illustrate the broader data integration challenge addressed by SAWGraph. The current system combines federal, state, environmental, hydrologic, agricultural, and spatial datasets from sources including USGS, EPA, USDA, and state agencies, as summarized in Table~\ref{tab:datasets}.

\begin{table}[p]
\caption{Datasets contained in SAWGraph and their sources, organized by graph.}
\label{tab:datasets}
\resizebox{\columnwidth}{!}{%
\begin{tabular}
{
|>{\raggedright}p{0.15\linewidth}
>{\raggedright}p{.60\linewidth}
p{0.25\linewidth}|}
\hline
\textbf{Theme} &  \textbf{Dataset} & \textbf{Source} \\
\hline

        \rowcolor[HTML]{D3D3D3}
        \multicolumn{3}{|l|}{\textbf{PFAS Measurements} (PFAS-KG)} \\
        \hline
PFAS Samples &  \textbf{Water Quality Portal (WQP)}: PFAS sample results from surface and groundwater test locations (sites)& USGS, states and tribes, EPA \cite{wqp-2017,wqp} \\
PFAS Samples & \textbf{Maine Geographic Analysis Database (EGAD)}: PFAS sample results from Maine  & Maine Dept.\ of Environmental Protection \cite{egad} \\
PFAS Samples  & \textbf{Unregulated Contaminant Monitoring Rule (UCMR 3 \& 5)}: PFAS sample results from public water systems \& unregulated drinking water & EPA \cite{ucmr} \\
PFAS Releases & \textbf{Greenhouse Gas Reporting Program (GHG)} :  Regulated PFAS air release reports from facilities & EPA \cite{GHG}\\
\hline
        \rowcolor[HTML]{D3D3D3}
        \multicolumn{3}{|l|}{\textbf{Facilities and Industries} (FRS-KG)} \\
        \hline
Facilities & \textbf{Facility Registry Service / Envirofacts (FRS)}: standardized records about facilities of environmental interest from different state and EPA programs & EPA \cite{FRS, Envirofacts} \\
Industries & \textbf{North American Industry Classification System (NAICS)}: Industry Classification System to categories businesses and facilities & US Census Bureau \cite{NAICS} \\
Industry List & \textbf{PFAS Industries}: Industries to research for PFAS use compiled by ECOS working group & Environmental Council of the States (ECOS) \cite{ECOS-PFAS-2023} \\
Industry List &  \textbf{PFAS Handling Industry Sectors}: Industries compiled by EPA for PFAS Analytic Tools & EPA \cite{EPA-PAT-industries}  \\
        \rowcolor[HTML]{D3D3D3}
        \multicolumn{3}{|l|}{\textbf{Surface Water, Groundwater and Drinking Water} (Hydrology-KG)} \\
        \hline
Streams & \textbf{National Hydrography Dataset Flowlines (NHDPlus v2)}: Surface water flowlines (small catchment realizations) with downstream connectivity for network tracing & USGS \cite{nhdplusv2}\\
Lakes/Ponds & \textbf{National Hydrography Dataset Waterbodies (NHDPlus v2)}: Surface water bodies, named and unnamed, including ponds, lakes, and some marshes/wetlands & USGS \cite{nhdplusv2} \\
Wells & \textbf{Maine Well Database}: Public and private water wells & MGS \cite{mgswells} \\
Wells & \textbf{ILWATER}: Illinois water and engineering test wells & ISGS \cite{isgswells} \\
Aquifers &\textbf{Maine Significant Sand and Gravel Aquifer}  & MGS \cite{mgsaqs} \\
Aquifers & \textbf{Illinois Major Sand and Gravel Aquifers} & ISGS \cite{isgsaqs} \\
Drinking Water & \textbf{Safe Drinking Water Information System} : Basic information about public water systems & EPA \cite{sdwis} \\
Service Areas & \textbf{Public Water System Service Areas}: Delineated or modeled service area boundaries for public water systems & EPA \cite{sdwisareas} \\
\hline
        \rowcolor[HTML]{D3D3D3}
        \multicolumn{3}{|l|}{\textbf{Administrative Regions and Spatial Grid } (Spatial-KG)} \\
        \hline
Administrative Regions & \textbf{Administrative Regions}: States, counties and their boundaries, FIPS codes, and administrative organization & KnowWhereGraph \cite{Zhu-KWG-2025}\\
Administrative Regions & \textbf{County subdivisions}: Towns, townships, unorganized territories, etc. (admin regions level 3) & Census Bureau \cite{countysubs}  \\
Global Grid  & \textbf{S2 Level 13  cells}: Contiguous U.S. subset of global S2 grid & KnowWhereGraph \cite{stephen2024s2} \\
\hline
       \rowcolor[HTML]{D3D3D3}
        \multicolumn{3}{|l|}{ \textbf{Agriculture} (Ag-KG)} \\
        \hline
Crops & \textbf{Cropland Types}: Types of crops grown by S2 cell &   KnowWhereGraph~\cite{Zhu-KWG-2025}, USDA \cite{cropland}    \\ 
Soil Properties &  \textbf{Soil Survey (SSURGO)}: Key soil properties relevant to PFAS transport and retention, including  soil texture, soil organic matter, cation exchange capacity, and soil pH &  USDA \cite{ssurgo} \\ 
        \rowcolor[HTML]{D3D3D3}
        \multicolumn{3}{|l|}{\textbf{Chemical Informatics} (DSSTox-KG)} \\
        \hline
Chemicals & \textbf{DSSTox Database and CompTox Chemicals Dashboard 2.8} : Chemical identifiers and physicochemical and environmental fate properties from OPERA 2.8 for PFAS & EPA \cite{dsstox, comptoxPFASlist, williams2017comptox}\\
PFAS groups & \textbf{PFAS Family Tree}  & ITRC \cite{itrc, buck2011perfluoroalkyl} \\
\hline
\end{tabular}%
}
\end{table}

\vspace{-10pt}
\subsection{Architecture}\label{sec:architecture}
\vspace{-8pt}

\begin{figure}[t]
    \centering
    \includegraphics[alt={Conceptual diagram showing the ontologies six graphs as clouds with key classes within them and spatial and other connections between them},width=\linewidth]{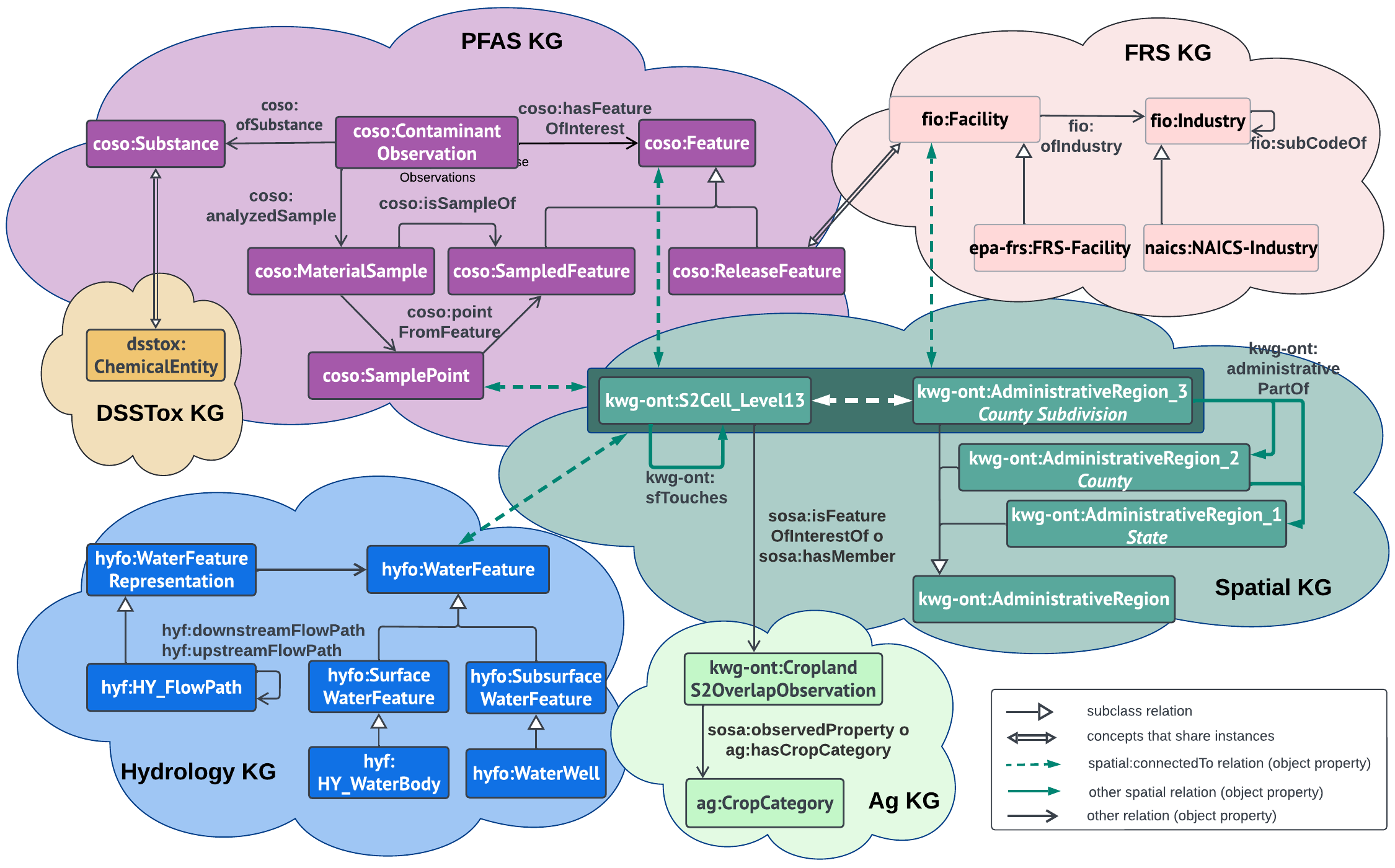}
    \caption{Illustration of the key concepts from the domain reference ontologies within the six individual graphs that form the SAWGraph OKN. Each color identifies one specific graph. The Level 13 S2 cells and the Level 3 administrative regions (county subdivisions such as towns or townships) within the dark green box reside in the Spatial KG but also serve as spatial reference entities that are spatially integrated with all other geolocated features, such as sample or release points or features, industrial facilities, waterbodies, and cropland observations. The integration is accomplished through the use of spatial:connectedTo relationships, shown as dashed green lines. Other spatial relationships are shown as solid green lines. Lines in black indicate key relationships between concept, including subclass relationships shown using white closed arrows and labeled domain-specific properties.}
    \label{fig:ontologyOverview}
\end{figure}

The cross-domain nature of PFAS contamination requires linking data across the six thematic areas, even though datasets across the themes are only loosely coupled and differ in structure and semantic model.
This motivates a modular, multi-graph architecture for SAWGraph composed of six interlinked theme-specific knowledge graphs that together form a small Open Knowledge Network as illustrated in Figure~\ref{fig:ontologyOverview}.
Each graph integrates and maintains data for one particular theme (e.g., PFAS observations, hydrology, facilities),  while cross-theme connections are established through a shared set of spatial entities and relationships. This design follows the Proto-OKN paradigm, enabling federated querying and integrated analysis across otherwise independent knowledge graphs.
The resulting architecture supports scalability and maintainability by allowing individual graphs to be extended or updated independently, while still contributing towards answering integrated queries across the full system.

\vspace{-10pt}
\subsection{Semantic Modeling} \label{sec:Ontologies}
\vspace{-8pt}

The modular architecture of SAWGraph is mirrored by a modular semantic modeling approach. While individual graph components organize data within specific domains, a set of linked and interoperable \emph{ontologies} provides the semantic foundation needed to integrate heterogeneous datasets and support interoperability across domains. The ontologies provide and formally define the relevant domain concepts (classes), relationships (properties), and logical axioms used to organize and query the graph.

The ontologies are expressed in OWL 2 DL \cite{owl} and therefore go beyond controlled vocabularies or standardized labels. They define concepts and relationships in a machine-interpretable way through logical axioms that distinguish different classes of entities, constrain how they can be related, capture characteristics of relationships such as symmetry and transitivity, and describe how combinations of multiple relationships imply new ones.

Within SAWGraph, ontologies serve two complementary roles. Individually, they standardize terminology, formalize vocabularies, and define classification schemes within specific domains, such as chemical entities from the U.S. EPA's DSSTox database or facilities from its Facility Registry Service. Collectively, they provide a shared abstraction of concepts across domains and datasets, allowing querying through a common language.
The ontologies also enable reasoning over the graph. Their logical axioms make it possible to infer implicit knowledge from explicit statements, thereby exposing relationships that would otherwise require users to understand source-specific schemas or construct complex queries manually. By embedding semantic complexity in the ontologies and materializing select implicit knowledge through reasoning, SAWGraph enables users to work with a more consistent and intuitive schema. It allows users to focus on analysis rather than data integration details.

To systematically support both within-domain integration and cross-domain interoperability, the semantic model combines three types of ontologies: (i) \emph{domain reference ontologies}, which define the core structure of each thematic graph; (ii) \emph{dataset ontologies}, which map individual datasets into these domain models; and (iii) reused \emph{generic ontologies} and vocabularies, which provide common representations for concepts used across domains, such as space, time, measurements, and provenance. These ontologies are summarized in Tables~\ref{tab:ontologies} and \ref{tab:refontologies}.

\vspace{2pt}
\textbf{Domain Reference Ontologies.}
At the core of this architecture are \textit{domain reference ontologies} (DROs) \cite{Hahmann-GWML2-2018}, which establish unifying semantic models for each thematic graph (listed first for each graph in Table~\ref{tab:ontologies}). By defining the key concepts and relationships of a domain, such as environmental observations, hydrologic features, or industrial facilities, they enable heterogeneous datasets to be integrated and queried through a shared, dataset-independent interface.  
For example, the Contaminant Observation and Measurement Ontology (ContaminOSO) \cite{Hahmann-COSO-2025} enables PFAS monitoring datasets with different structures and terminologies to be queried uniformly through shared concepts such as sampling locations, observed substances, and measured concentrations.
DROs therefore play a central role in semantic integration by connecting heterogeneous datasets within a domain and providing a stable abstraction layer for users and applications. Importantly, connections across domains are also established at the level of these reference ontologies, allowing queries to traverse multiple graphs—for example, linking contamination observations to hydrological pathways and potential industrial sources. Although the DROs were newly developed for SAWGraph, they are intended as general domain models and were designed for reuse beyond this project. At the same time, they reuse and build on existing generic ontologies as described in more detail momentarily.

\begin{table}[t]
    \centering
    \caption{\textbf{Overview of key ontologies by graph.} The domain reference ontologies (DRO) form the upper organizing layer for each graph, and are extended by dataset ontologies (available at \url{https://github.com/SAWGraph}). }
    \label{tab:ontologies}
    \begin{tabular}
    {>{\raggedright\arraybackslash}p{0.20\linewidth}
    >{\raggedright\arraybackslash}p{0.1\linewidth}
    >{\raggedright\arraybackslash}p{0.63\linewidth}
    >{\raggedright\arraybackslash}p{0.05\linewidth}}
        \hline
        Ontology & Type & Description & \\
        \hline
        \rowcolor[HTML]{D3D3D3}
        \multicolumn{4}{|l|}{\textbf{Spatial-KG} \textit{and cross-graph spatial integration}} \\
        \hline
        Spatial & DRO & \textbf{SAWGraph Spatial Ontology}: KWG-Ont extension that simplifies querying of spatial relations& \cite{schweikert2025sawgraph} \\
        \hline
        \rowcolor[HTML]{D3D3D3}
        \multicolumn{4}{|l|}{\textbf{PFAS-KG}} \\
        \hline
        ContaminOSO & DRO & \textbf{Contaminant Observations and Samples Ontology}: SOSA extension that models observations from environmental sampling and release of contaminants & \cite{Hahmann-COSO-2025} \\
        us-wqp & Dataset & Ontology for Water Quality Portal &  \\
        us-ghg & Dataset & Ontology for EPA Greenhouse Gas Reporting & \\
        us-ucmr & Dataset & Ontology for EPA UCMR &  \\
        me-egad & Dataset & Ontology for Maine Environmental and Geographic Analysis Database &  \\
        \hline
        \rowcolor[HTML]{D3D3D3}
        \multicolumn{4}{|l|}{\textbf{Hydrology-KG}} \\
        \hline
        HyFOPlus & DRO & \textbf{Hydrology Foundational Ontology Plus}: Integrated surface and groundwater model that draws upon HY\_Features \cite{Dornblut-HYFeatures-2013}, HyFO \cite{Hahmann-GWML2-2018}, GWML2 \cite{GWML2-2018} and aligns with Geoconnex \cite{geoconnex}. & \cite{hyfoplus} \\
        us-wbd & Dataset & Ontology for USGS Watershed Boundary Dataset &  \\
        us-nhdplusv2 & Dataset & Ontology for USGS National Hydrology Dataset NHDPlus v2 &  \\
        us-sdwis & Dataset & Ontology for EPA Safe Drinking Water Information System &  \\
        me-mgs & Dataset & Ontology for Maine Geological Survey data &  \\
        il-isgs & Dataset & Ontology for Illinois State Geological Survey data &  \\
        \hline
        \rowcolor[HTML]{D3D3D3}
        \multicolumn{4}{|l|}{\textbf{FRS-KG}} \\
        \hline        
        FIO & DRO & \textbf{Facilities and Industries Ontology}: Models facilities, industries, organizations and their relationships & \cite{schweikert2025fio} \\
        naics & Dataset & Ontology for North American Industry Classification System&  \\
        us-frs & Dataset & Ontology for EPA Facility Registry Service & \\
        \hline
        \rowcolor[HTML]{D3D3D3}
        \multicolumn{4}{|l|}{\textbf{Ag-KG}} \\
        \hline
        AG & DRO & \textbf{SAWGraph Agriculture Ontology}: Extension of SOSA and KWG-Ont that models crop and soil observations & \cite{sawgraph-ag} \\
        usda-cropland & Dataset & Ontology for USDA Cropland data summarized by S2 cells from KnowWhereGraph&  \\
        us-ssurgo & Dataset & Ontology for SSURGO data summarized by S2 cells adopted from KnowWhereGraph &  \\
        
        \hline
        \hline
        \rowcolor[HTML]{D3D3D3}
        \multicolumn{4}{|l|}{\textbf{DSSTox}} \\
        \hline
        DSSTox & DRO & \textbf{DSSTox Ontology}:  Represents chemical substances and their properties based on the Distributed Structure-Searchable Toxicity database & \cite{comptoxOntology} \\
        pfas & Custom & DSSTOX Ontology extension with a PFAS family tree & \\
        \hline
    \end{tabular}
\end{table}

\vspace{2pt}
\textbf{Dataset Ontologies.}
Individual datasets are incorporated through \textit{dataset ontologies}, which capture their source-specific schemas and terminologies. Listed in Table~\ref{tab:ontologies} after the DRO for each individual graph, these ontologies act as adapters between individual datasets and the shared domain model. They align dataset-specific entities, attributes, and values with the concepts and relationships defined by the domain reference ontology. This approach preserves the richness and provenance of the original data while making them interoperable within the broader system.  
By separating dataset-specific semantics from the domain-level model, SAWGraph can accommodate new datasets or evolving data formats without requiring changes to the domain reference ontologies or to queries built upon them. This separation supports extensibility and allows the system to evolve as new data sources and use cases emerge.

\vspace{2pt}
\textbf{Reused Ontologies and Vocabularies.}
In addition to the domain reference and dataset ontologies, SAWGraph reuses a range of established ontologies and vocabularies that provide common representations for concepts occurring across multiple domains.
Reusing these resources promotes consistency within SAWGraph while also improving interoperability with other knowledge graphs. 
The reused ontologies are summarized in Table~\ref{tab:refontologies}. They support the representation of geospatial features and relationships (GeoSPARQL), temporal information (OWL-Time), observations and measurements (SOSA), quantities and units (QUDT), spatial and temporal aggregates (STAD), and plant and animal sample materials (FOODON). Additional vocabularies, including PROV-O, DCTerms, SKOS, and schema.org, are used for provenance and metadata annotations.

\begin{table}[t]
\centering
    \caption{\textbf{Overview of Reused Ontologies}}
    \label{tab:refontologies}
\begin{tabular}
{|>{\raggedright\arraybackslash}p{0.15\linewidth}
    >{\raggedright\arraybackslash}p{0.74\linewidth}
    >{\raggedright\arraybackslash}p{0.07\linewidth}|
    }
        \hline
        \textbf{Ontology} &  \textbf{Description} &  \\
        \hline \hline
        GeoSPARQL &  	OGC standard for representing and querying coordinate-based geometric location information (points, polylines, and polygons). & \cite{GeoSPARQL,battle2011geosparql} \\
        KWG-ONT &  KnowWhereGraph Ontology for representing geospatial data (Administrative Regions, Precomputed Topological Relations) and fine-grained topological relations. & \cite{shimizu2024KWG-Ont} \\
        OWL-Time &  OWL Time for representing dates and times. & \cite{hobbs2006time} \\
        SOSA &  Semantic Sensor Network Ontology, for describing sensors and their observations. & \cite{janowicz2019sosa} \\
        QUDT  & Ontology of quantity and unit standards for representing contaminant measurements results.& \cite{qudt}\\
      
        STAD  & Spatial and Temporal Aggregate Data Ontology for representing measurement kinds and distinguishing individual from aggregate contaminant measurements. & \cite{wiafekwakye2026stad} \\
        FOODON & Food Ontology covering parts of animals, plants and fungi and their derived food products; also includes NCBITaxon organism taxonomy terms. Used to describe material sample types. & \cite{FOODON} \\
        PROV-O &  Provenance Ontology for metadata annotations. & \cite{prov-o} \\
        DCTerms & Dublin Core Metadata Terms for human-readable annotations. & \cite{dcterms}  \\
        SKOS & Simple Knowledge Organization System & \cite{skos} \\
        schema.org & Community developed vocabulary for standardized annotations & \cite{schema.org} \\
        \hline

\end{tabular}
\end{table}

\vspace{-10pt}
\subsection{Graph Construction} \label{sec:Graph}
\vspace{-8pt}

The ontologies provide a shared semantic model for querying and interacting with these heterogeneous source datasets. The goal of graph construction is to transform the datasets into interoperable knowledge graphs that conform to this semantic model. This process requires more than simply loading the source datasets into a graph database. Rather, the data must first be transformed into RDF representations that instantiate the ontology classes and relationships through a process commonly referred to as \emph{triplification}. 
The resulting graphs are then further enriched by materializing implicit knowledge through ontology-based reasoning and by precomputing and adding spatial relationships. Together, these steps produce a semantically and spatially integrated knowledge network that supports consistent querying across datasets and domains.

\vspace{2pt}
\textbf{Triplification of Data.}
The datasets were converted to RDF through custom Python scripts and transformation templates \cite{ROBOT}, which are shared through the project's GitHub repositories at \href{https://github.com/SAWGraph/}{https://github.com/SAWGraph/} . Our agile development approach started with the datasets and parts thereof that were deemed most important for the use cases and then iteratively ingested additional parts of datasets and new data sources, updating and extending the ontologies when needed. Regular verification against the ontologies using Protégé's \cite{protege} interface and integrated reasoners and validation against queries associated with the use cases in close collaboration with domain experts supported the agile triplification process. 
Persistent, globally resolvable identifiers--- International Resource Identifiers (IRIs)---are used for consistency and interoperability. They include the reuse of existing IRIs wherever possible as well as the minting of new IRIs via services such as \href{w3id.org}{w3id.org} and \href{purl.archive.org}{purl.archive.org}.

\vspace{2pt}
\textbf{Materialization of Explicit Semantics.}
Ontologies provide the means for knowledge graphs to reason over all explicit knowledge and infer new, implicit knowledge in the form of additional triples. That is, the reasoner applies the logical rules defined in the ontologies to the explicit triples in the data to materialize additional triples implicit within the data. This occurs during graph construction or at query time. In SAWGraph, four of every five triples are inferred, a substantial expansion of the knowledge graphs. For example, with the help of the ontologies a sample of type ``skinless fillet'' is inferred to also be an ``animal tissue sample'', an ``animal material sample'', a ``biota sample'', and a ``material sample'' (in order of increasing generality). For stream networks, connectivity is defined explicitly only for connected pairs of segments. However, if segment A flows to segment B (explicit) and segment B flows to segment C (explicit), a  reasoner can infer the implicit indirect relationship that segment C is downstream of segment A simply from the declaration that the downstream relation is transitive.

\vspace{2pt}
\textbf{Precomputation of Spatial Linkages.} 
Calculating geospatial relations on-the-fly in a knowledge graph with billions of triples is, at best, computationally challenging, but precomputing and storing all possible spatial relations is equally impractical \cite{schweikert2025sawgraph}. 
Instead, we adopted and refined an approach from KnowWhereGraph~\cite{stephen2024s2} to topologically enrich a knowledge graph through precomputation and materialization of spatial relations between entities using a spatial ontology \cite{Hahmann-Ontology-2021}. As described in detail in \cite{schweikert2025sawgraph}, SAWGraph  materializes spatial relation between all geospatial features (e.g. water bodies, sample points, industrial facilities) with two types of reference entities. The first type are level 13 S2 cells \cite{s2,stephen2024s2}, which are quadrilateral grid cells of approximately  1.3 km$^2$ (ranging from 0.76 to 1.59 km$^2$). The second type are county subdivisions, such as towns or townships, which correspond to what the Database of Global Administrative Areas (GADM) calls level 3 administrative regions. These two kinds of spatial reference entities are stored in the Spatial Graph as described in Section \ref{ssec:spatial-graph}. The materialization approach allows users to query spatial connections between features using standard SPARQL\cite{SPARQL}\footnote{SPARQL is the W3C standard for retrieving information from data stored in RDF format.} queries without the need for on-the-fly geospatial calculations or data export to a conventional GIS environment. Limiting materialization to select types of reference entities limits the extra storage that is needed. The choice of reference entities was driven by the anticipated query needs: Linkages to county subdivisions directly cater to users working within specific geopolitical boundaries (e.g. towns, townships, counties, or states), while S2 cells enable proximity-based analyses irrespective of geopolitical boundaries. Section~\ref{sec:action} provides concrete examples of both.

\section{SAWGraph’s Graph Components}\label{sec:Architecture}
\vspace{-8pt}

We now briefly describe each of the graphs within the SAWGraph OKN, the data they host, and the specific ontologies used to structure them. 

\vspace{-10pt}
\subsection{The Spatial Graph}\label{ssec:spatial-graph}
\vspace{-8pt}
SAWGraph's Spatial Graph provides a foundation for integrating and querying geospatial data. It consists of administrative region data and Level 13 cells ($\sim$7.4M) S2 discrete global grid system (DGGS)~\cite{stephen2024s2,s2} covering the contiguous United States. The data originates from KnowWhereGraph \cite{Zhu-KWG-2025}, with some additional data and semantics. Administrative regions include states (51) and counties (3114) from KnowWhereGraph, while county subdivisions (e.g., towns or townships; $\sim$35k) have been added. They are hierarchically nested using the \textit{kwg-ont:administrativePartOf} relation and make it easier for users working with local governments to query specifically within such boundaries. S2 cells are not tied to any geopolitical boundaries and are useful for determining when geospatial features are near. Single cells can determine proximity up to $\sim$1.6 km while neighborhoods can be used to determine proximity up to $\sim$3.2 km or more (see \cite{schweikert2025sawgraph} for details). SAWGraph relies on the S2 cells and administrative regions as spatial reference entities to which all other spatial features are related to. For example, each sample point that is within a specific S2 cell or administrative region would have a \textit{kwg-ont:sfWithin} relation stored. For identifying these spatial reference entities and spatially relating features to them, the KnowWhereGraph spatial ontology \cite{shimizu2024KWG-Ont} is reused. However, we add \textit{spatial:connectedTo}~\cite{sawgraph-spatial} as a single spatial relation that encompasses all forms of spatial connectivity. It simplifies querying in most cases: users do not need to worry about the exact nature of the connectivity (within, intersecting, touching, or overlapping) between two entities to query them.

\vspace{-10pt}
\subsection{The PFAS Graph}
\vspace{-8pt}
The PFAS Graph contains observational data related to PFAS. This primarily includes PFAS environmental sampling results of water, air, soil, plants and animals, but it also includes PFAS release reports from facilities. 

This graph is structured using the ContaminOSO ontology \cite{Hahmann-COSO-2025}, an extension of SOSA \cite{janowicz2019sosa} specifically developed to support environmental sampling and environmental release reports of contaminants. PFAS sample observations ($\sim$1.1m) and PFAS release observations ($\sim$11k) (collectively referred to as \textit{coso:ContaminantObservation}s) are tied to the precise sample locations (\textit{coso:Point}) and the sampled geospatial features of interest (\textit{coso:Feature} such as a well or lake). Observations also link to the chemical substance that was analyzed (\textit{coso:Substance}) and to the analysis results (\textit{coso:ContaminantMeasurement}), which are represented using the QUDT \cite{qudt} and STAD \cite{wiafekwakye2022stad,wiafekwakye2026stad} ontologies for measurements, units and statistical aggregations. ContaminOSO additionally models various sampling metadata, including procedures and result qualifiers (minimum detection limit and quantitation limits), and taxonomically organizes different sample materials \textit{coso:MaterialSample} such as water (e.g. groundwater vs. surface water), air, soil, or plant or animal tissue samples. The tissue samples are further refined using distinctions based on FOODON \cite{FOODON} (for plant and animal parts) and NCBITaxon \cite{NCBITaxon} (for species) as described in \cite{schweikert2026foodon}. 
The PFAS sampling data originate from federal sources like the Water Quality Portal (currently covering 29 states) and the Safe Drinking Water Information System, as well as state specific datasets such as PFAS samples from Maine's Environmental and Geographic Database (EGAD). The PFAS graph also supports representing PFAS release reports from datasets such as the Greenhouse Gas Reporting program (GHG), with planned extension to also add data from the Toxic Release Inventory (TRI) and the National Pollutant Discharge Elimination System (NPDES) \cite{Envirofacts}. 

\vspace{-10pt}
\subsection{The DSSTox Graph}
\vspace{-8pt}
The DSSTox Graph represents basic chemical information for identifying and organizing the chemicals referred to in the PFAS graph. The information is derived from EPA’s Distributed Structure-Searchable Toxicity (DSSTox) database \cite{dsstox,comptoxPFASlist}. 
Chemical entities are identified using DSSTox substance identifiers (DTXIDs), enabling the representation of structurally defined PFAS and substances for which no characteristic chemical structure is available. The current implementation includes the 40 PFAS compounds most commonly analyzed in environmental monitoring programs and covered by EPA Method 1633.

The chemical identifiers are organized into PFAS families using guidance from the Interstate Technology \& Regulatory Council (ITRC) classification framework \cite{itrc} together with input from domain experts, as described in \cite{comptoxOntology}. For PFAS with associated structural information, the graph incorporates alternative identifiers, such as International Chemical Identifiers (InChI) and Chemical Abstract Service Registry Numbers (CASRN), and chemical descriptors from CompTox, including the length of the carbon chain, the number of fluorine atoms and carbon-fluorine bonds, the functional group, and the average mass. Future extensions will incorporate additional physicochemical properties and environmental fate and transport information from CompTox and related resources.

Chemical substances referenced throughout the PFAS graph are aligned to DSSTox entries. These alignments were established through the use of CASRN and InChI keys and expert validation. In the current implementation, the DSSTox graph is embedded within the PFAS graph. As the chemical knowledge component expands, it is planned to be deployed as a standalone graph.

\vspace{-10pt}
\subsection{The Hydrology Graph}
\vspace{-8pt}
The Hydrology Graph contains surface water and groundwater features because of their relevance as PFAS transport and exposure pathways. It integrates data on rivers and streams, lakes and ponds, aquifers, and water wells, supporting a comprehensive representation of hydrological systems across feature types.

The graph is structured using the HyFOPlus ontology, an extension and OWL2 implementation of the Hydro Foundational Ontology (HyFO) \cite{Brodaric-HIC-2014,Brodaric-WaterFeatures-2017,Hahmann-GWML2-2018}. HyFOPlus leverages and aligns existing hydrological schemata, especially HY\_Features (HYF)~\cite{Dornblut-HYFeatures-2013} and GroundWater Markup Language 2 (GWML2)~\cite{GWML2-2018,Hahmann-GWML2-2018}, to provide a unified semantic framework that connects surface water and groundwater features. 

Surface water data are primarily derived from the National Hydrography Dataset Plus (NHDPlus v2) \cite{nhdplusv2} and currently include flowlines ($\sim$435k) and lakes and ponds ($\sim$73k) from the New England, Ohio River, and upper Mississippi River basins. 
Flowlines represent the fundamental units of streams and rivers and encode upstream-downstream relationships, while other surface water bodies are linked through these flow networks.
Drinking water systems and their service areas are incorporated  from the Safe Drinking Water Information System (SDWIS) \cite{sdwis} and the public water system service area dataset compiled by EPA \cite{sdwisareas}. Additional national datasets, including the Watershed Boundary Dataset \cite{wbd}, are planned to be added in the near future. 
Ground water data includes state data about private wells ($\sim$533k) and aquifers ($\sim$8k) for Maine and Illinois from their respective state geological surveys. %

Together, these data enable the representation of hydrological connectivity and support analyses of potential contaminant transport through both surface and subsurface pathways. This includes tracing downstream movement of contaminants from potential sources and exploring upstream connections to identify possible origins, as well as examining groundwater interactions through aquifers and wells.

\vspace{-10pt}
\subsection{The FRS Graph}
\vspace{-8pt}
The FRS graph represents facilities and their associated industries across the contiguous United States. It is primarily populated with data from the U.S.\ EPA Facility Registry Service (FRS) \cite{FRS}, which provides information on facilities of environmental interest, including industrial, commercial, and institutional sites, sites of potential PFAS accumulation (e.g. waste processing facilities, brownfields, superfunds) and vulnerable infrastructure (e.g. public water systems). 

The graph is structured around the Facilities and Industries Ontology (FIO) \cite{schweikert2025fio}, which supports linking geolocated facilities to industries from hierarchical industry classification systems. 
Facilities are primarily categorized using the North American Industry Classification System (NAICS) \cite{NAICS}, enabling analysis of facilities based on industry groupings of varying granularity.  The graph also contains links between facilities and associated records (\textit{epa-frs:Record}) for permitting, reporting, and regulatory actions across federal and state environmental programs.
The graph also incorporates collections of industries associated with PFAS usage, derived from sources such as~\cite{ECOS-PFAS-2023, DeSilva2021}, and represented using \textit{fio:IndustryCollection}.

The FRS graph provides comprehensive coverage across the contiguous United States ($\sim$4.8 million facilities), supporting the identification of potential contamination sources, accumulation sites, or vulnerable water and agricultural infrastructure in relationship to PFAS sample observations. More broadly, it supports a variety of geospatial applications beyond environmental contamination, such as for the identification and location of various commercial and institutional activities. 

\vspace{-10pt}
\subsection{The Agriculture Graph}
\vspace{-8pt}

The Agriculture Graph, still in development, integrates data on crop distribution and soil characteristics to represent the agricultural context relevant to PFAS contamination. It combines (i) geospatial data on crop types derived from the USDA Cropland Data Layer \cite{cropland}, and (ii) soil properties from the Soil Survey Geographic Database (SSURGO) \cite{ssurgo} that influence contaminant behavior.

The graph is structured using an agriculture domain ontology that reuses and extends SOSA concepts for observations, following KnowWhereGraph's model of summarizing crop and soil observations using level 13 S2 grid cells. Additional semantic structure is introduced through a hierarchical classification of crop types, where individual crop types (e.g., \textit{corn}) are organized into higher-level categories (e.g., \textit{food crop}) and subcategories (e.g., \textit{grain}). This hierarchy enables querying and analysis at varying levels of abstraction, for example supporting crop- and category-level exposure assessments.

Soil data represent physical and chemical properties associated with PFAS mobilization or immobilization as a key factor in transport and retention. Based on domain expert input, four key soil properties are included: (i) soil texture class, (ii) soil organic matter, (iii) cation exchange capacity, and (iv) soil pH.
These properties are represented as observable properties of soil units (e.g., map units and horizons), enabling a fine-grained representation of environmental variability.

Together, these data support the integration of agricultural and environmental information within SAWGraph and enable analyses that relate contamination observations to crop systems and underlying soil conditions.

\section{User Interaction and Tools}\label{sec:Use}
\vspace{-8pt}

The ultimate purpose of the SAWGraph OKN is to support research and decision-making. 
To fully support the guiding use cases, as well as other broader integrative analyses, multiple modes of interaction are provided. 

The most direct access mechanism is through SPARQL endpoints, which allow users to query individual graphs or perform federated queries across multiple graphs. Hosted as part of the shared Fabric Infrastructure at \url{https://okn.us/}, these endpoints enable technically advanced users to construct and execute precise queries that retrieve specific data or knowledge. They also support automated query generation and graph exploration using large language models (LLMs). 
At the same time, many intended users, including agency staff, project managers, decision makers, and researchers, have limited experience with semantic technologies and query languages.
To make SAWGraph accessible to them, the project placed a significant emphasis on developing user-facing interfaces that support common analytical tasks without requiring SPARQL expertise. 

Throughout the development process, Google Colab Notebooks were used to prototype analyses and visualize query results, particularly as interactive maps, to gather stakeholder feedback on both the analytical capabilities (i.e., the knowledge that can be extracted) and effective approaches for presenting results (i.e., how users may explore the knowledge). 
This iterative and collaborative process informed the design of two web-based interfaces that demonstrate SAWGraph's capabilities, which are linked from the project's website at \url{sawgraph.github.io}. The first interface, described in Section~\ref{sec:prebuilt}, is a dashboard that allows users to execute a collection of predefined analyses using customizable parameters. The second one, described in Section~\ref{sec:workflows}, supports the construction of custom PFAS analyses without requiring SPARQL expertise. 
Both interfaces rely on parameterized SPARQL query templates in the background. One set of templates is used to retrieve and populate available analysis parameters and options (e.g., locations, chemicals, facilities, or time periods), while a second set executes the corresponding federated analyses across the linked graphs by leveraging the encoded semantic and spatial relationships.

\vspace{-10pt}
\subsection{Exploring Prebuilt Analyses}\label{sec:prebuilt}
\vspace{-8pt}

\begin{figure}[p]
    \centering
    \includegraphics[alt={Screenshot of the dashboard showing an analysis with the parameters on the left and the results, including a map display, on the right},width=\linewidth]{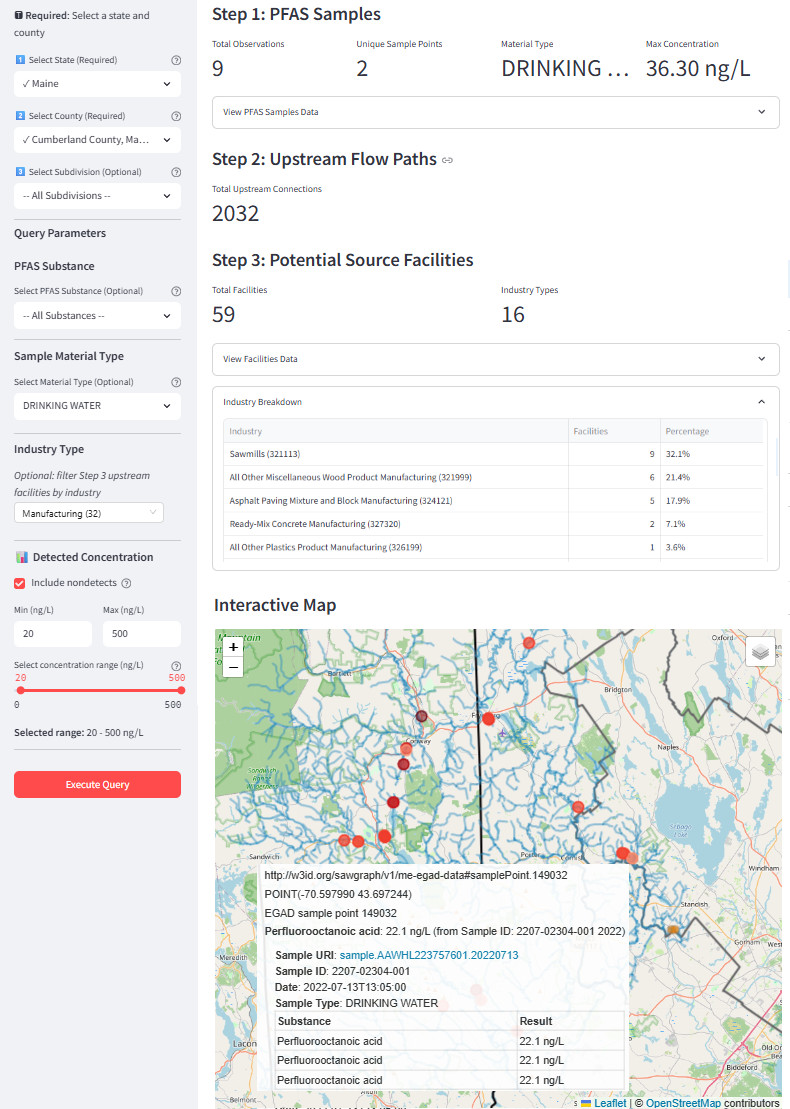}
    \caption{Screenshot of the web-based dashboard for querying the graph using prebuilt query templates. This query visualizes the location and test results for drinking water samples in Cumberland County, Maine, and various manufacturing facilities that are upstream thereof. The location and other parameters can be chosen by the user on the left-hand side.}
    \label{fig:streamlit}
\end{figure}

The first user interface is a simple dashboard that makes select prebuilt analyses of broad interest easily accessible. Users can run each analysis with custom parameters and locations of their choice (e.g. a specific state or county) but the tool does not allow users to alter the structure of the queries themselves. The currently available analyses reflect the three motivating use cases and their associated stakeholder needs:
\begin{itemize}
    \item Explore PFAS monitoring results by summarizing, filtering and mapping sample observations near specific types of facilities , such as landfills, airports, dry cleaners, or certain types of manufacturing facilities. Results can be filtered by geographic region, industries classification (e.g., all manufacturing industries or only chemical manufacturing), and characteristics of samples or their results, including sample type, tested substance, or measured concentration).  %
    \item Assess potential impacts of contamination by examining areas downstream of elevated sample results or industries of interest. Users can identify potentially affected drinking water supplies, agricultural operations, and connected groundwater resources, including wells that may draw from aquifers associated with known PFAS contamination.
    \item Identify potential contamination sources for further investigation by tracing upstream from monitoring locations and identifying facilities or activities that may contribute to observed PFAS concentrations. Figure~\ref{fig:streamlit} illustrates one example of such an analysis in the interface. 
\end{itemize}

\vspace{-10pt}
\subsection{Building Complex Analysis Workflows}\label{sec:workflows}
\vspace{-8pt}

The second interface, the SAWGraph Explorer, is geared towards domain experts, allowing them to build highly customized geospatial queries that explore connections between any of the integrated features (water features such as wells or surface water bodies, facilities, or potentially impacted features such as agricultural operations) and/or observations (either reported sample results or reported releases). 

\begin{figure}[p]
  \centering
  \includegraphics[alt={Screenshot of the query builder in SAWGraph Explorer, showing example parameters for the three blocks for the query ``What PFOA or PFOS samples in Kennebec or Somerset Counties in Maine are near ($\sim$2 miles) of Solid Waste Landfill facilities (NAICS code 562212)''},width=\columnwidth]{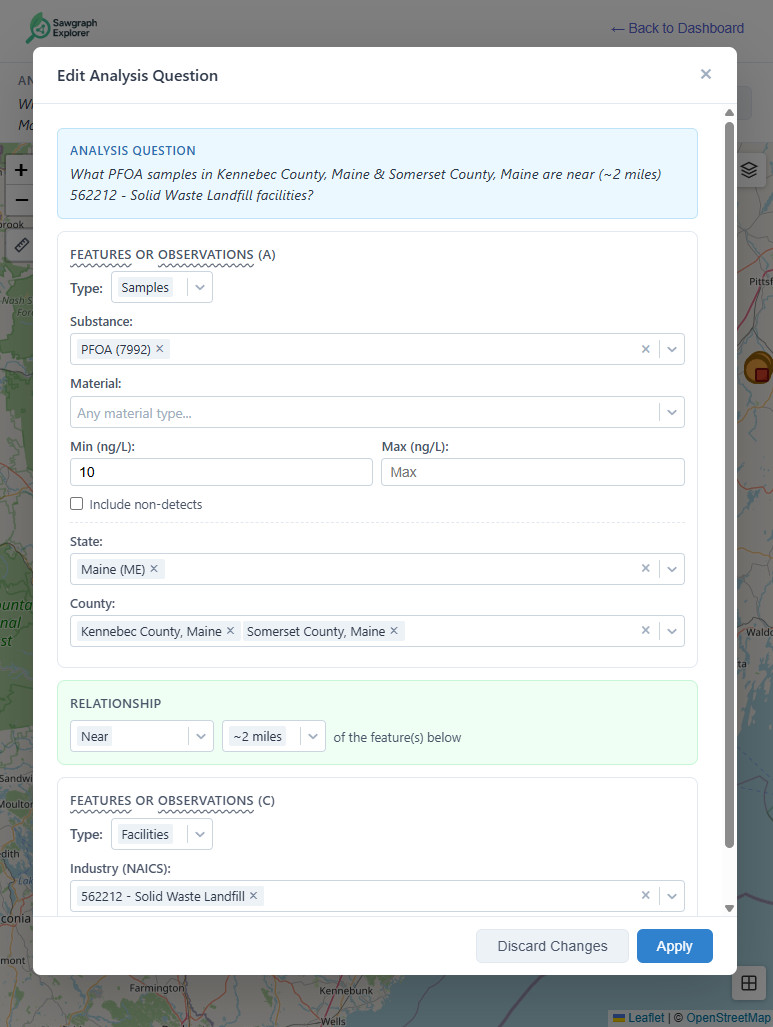}
  \caption{The query builder in the SAWGraph Explorer decomposes analytical questions into three configurable blocks: a primary class of entities (here PFOA samples in Kennebec or Somerset counties in Maine), a spatial relationship (here within 2 miles, could also be  downstream or upstream), and a secondary class of entities (here Solid Waste Landfills facilities). Both the primary and secondary entities can be refined with type-specific filters (e.g. facilities can be filtered by NAICS industry codes, while sample observations can be filtered by the sample medium, tested substance (here PFOA) or detected concentration (here a minimum of 10 ng/L).}
  \label{fig:query-builder}
\end{figure}

The SAWGraph Explorer also offers a set of prebuilt queries, but they only serve as starting points. Users can edit them or create entirely new workflows that follow the same three-part block structure shown in Figure~\ref{fig:query-builder} through a user-friendly workflow editor. The tool then executes the corresponding SPARQL queries in the background and renders the results on an interactive, layered map for further exploration, sharing, or export. 
In this way, users can construct and customize a broad range of analysis workflows without familiarity with SPARQL.

The design of this user interface was iteratively developed through wireframes and evaluated through task-based usability testing with domain users, where participants successfully completed representative analysis tasks such as modifying queries, applying filters, and exploring results. The feedback from these evaluations informed the refinement of the interface and guided its implementation, ensuring that the tool remained both expressive and accessible to its intended users.

\section{SAWGraph in Action} \label{sec:action}
\vspace{-8pt}
Through its integrated knowledge graphs and user-facing tools, SAWGraph offers insights in response to a range of stakeholder-driven analytical questions and decision-making tasks.
This section presents representative questions together with selected examples that illustrate how answers are derived by combining information across multiple graph components. It first discusses the three motivating use cases and then reviews broader analytical capabilities enabled by SAWGraph.

\vspace{-10pt}
\subsection{Use Case 1: Understanding Monitoring Results and Coverage}\label{sec:UseCase1}
\vspace{-8pt}

A central challenge for PFAS decision-making is understanding where monitoring has occurred, what has been detected, and where important gaps remain. 
State agencies have led much of the monitoring effort for these emerging contaminants, as federal testing and reporting requirements have been largely restricted to public water systems and a limited set of industrial releases.
As a result, this use case primarily targets state environmental toxicologists and related decision makers across domains such as groundwater, agriculture, wildlife, public health, and marine resources. These users often seek to assess sampling patterns within their own state, often focused on specific sample types such as groundwater, private wells, soil, or biota; or to compare them to regions in other states that share similar industrial, hydrogeological, or soil characteristics to inform testing priorities.
Representative questions that SAWGraph can answer include:
\begin{enumerate}
\item Where have PFAS samples been collected and what concentrations were observed? What PFAS are observed at the highest concentrations? 
\item What do the sample results show near specific types of facilities (e.g. landfills, airports, or chemical manufacturing facilities)? 
\item What percentage of private wells have been tested in each county? 
\item Which regions or watersheds have the least PFAS monitoring coverage?
\item Where are sample points which tested above 4 ppt for at least 3 different PFAS chemicals? 
\end{enumerate}

Consider Question 3 as an example, which is particularly relevant to state agencies, as private wells are largely unregulated and testing remains uneven across jurisdictions. This question may highlight disparities in monitoring coverage. Identifying counties with low coverage can help prioritize outreach, guide additional sampling, and better assess potential exposure risks.
Within SAWGraph, this question can be answered using the Spatial KG (administrative regions), Hydrology KG (location of private water supply wells) and PFAS KG (sampling observations linked to features such as ``private water supply wells'').

Prebuilt analyses, prototyped and shared as Google Colab notebooks and through the dashboard (Section~\ref{sec:prebuilt}), enabled users to quickly compute, summarize, and visualize testing coverage across administrative regions (e.g. counties in  Maine). 
Users can explore the results of these kinds of questions on the dashboard's interactive maps. 
It can be easily customized to study different regions, time periods, sample media, or subsets of PFAS compounds, thereby enabling users to identify areas where testing is sparser.

\vspace{-10pt}
\subsection{Use Case 2: Assessing and Mapping Impacts and Risks}\label{sec:UseCase2}
\vspace{-8pt}

Assessing PFAS risk requires more than identifying contaminated locations. Decision makers must also determine which water systems, ecosystems, agricultural areas, and communities may be affected through potential exposure pathways. 
By connecting information across these domains, SAWGraph supports more targeted testing, outreach, and remediation efforts.
Representative analytical questions include:

\begin{enumerate}[resume]
\item What percentage of private well water tests in each county reported a contamination level above 20 ppt for any individual PFAS?
\item What private water wells may be hydrologically connected (via common aquifers) to private water wells where PFAS has been detected? 
\item Which watersheds have the highest average PFOA contamination load? 
\item What crops are commonly grown in areas with elevated PFAS contamination in soil or water?
\item Which communities are served by water systems where PFAS contamination has been detected?
\end{enumerate}

By incorporating measured concentrations for all samples, Question 6 is a direct extension of the coverage-oriented Question 3 from Use Case 1. Areas with a high proportion of contaminated samples (e.g., private water well samples) may warrant additional investigation, even when overall testing coverage remains limited. 

Question 7 illustrates how SAWGraph can identify how exposure risks may propagate beyond locations where contamination has already been observed. 
By identifying all wells that are linked to wells with detected PFAS contamination via a common aquifer, decision makers can prioritize additional testing and identify populations that may be at elevated risks.
This analysis combines information about contamination observations from the PFAS KG with information about aquifers and wells from the Hydrology KG. The Spatial KG establishes the spatial connectivity between the set of features. 

Both analyses are currently implemented as Google Colab notebooks, while Question 7 is also available through the SAWGraph dashboard (Section~\ref{sec:prebuilt}), where users can specify geographic regions, PFAS compounds, and contamination thresholds and visualize the results on interactive maps.

\vspace{-10pt}
\subsection{Use Case 3: Tracing Potential Contamination Sources}\label{sec:UseCase3}
\vspace{-8pt}

Identifying potential PFAS sources and understanding how contamination may spread through environmental systems are important tasks for environmental scientists, regulators, and agency investigators.
Such analyses require connecting contamination observations to potential sources and transport pathways across multiple domains\footnote{While spatial proximity and hydrologic connectivity can help identify candidate sources and plausible pathways, they are generally insufficient on their own to establish the origin of contamination.}. SAWGraph supports both site-specific tracing and broader pattern discovery by integrating contamination observations with surface and subsurface hydrologic networks, facility information, and spatial relationships. 
Representative analytical questions include:

\begin{enumerate}[resume]
\item What PFAS have been detected at concentrations above 4 ppt in groundwater samples near landfills?
\item What facilities are located upstream of a sampling site where PFAS contamination has been detected?
\item What hydrological pathways connect specific types of industries or sources to downstream monitoring locations?
\item What are all the fish samples downstream from a contaminated surface water sample?
\item What crops are grown close to a river within 20 km downstream of a particular facility? 
\end{enumerate}

Question 12 illustrates how hydrological connectivity can be used to trace potential contamination sources. Identifying facilities upstream of contaminated sites supports targeted investigations and can help reveal associations between specific industries and PFAS compounds.
Answering this question draws from the PFAS KG (samples), Hydrology KG (upstream connectivity), FRS KG (facilities) and Spatial KG (spatial connectivity) to trace the hydrological linkage between sample points and upstream facilities. 

Prebuilt workflows in the SAWGraph Explorer (Section~\ref{sec:workflows}) allow users to conduct upstream and downstream tracing analyses that link sample observations to candidate sources, with options to filter by sample type, PFAS compound, concentration thresholds, geographic region, or facility characteristics. Refer to \cite{schweikert2025sawgraph} for an in-depth discussion of a downstream tracing workflow and the queries involved.

\vspace{-10pt}
\subsection{Supporting Diverse Analytical Contexts}\label{sec:OtherUseCases}
\vspace{-8pt}

While SAWGraph has been designed around the three guiding use cases, its integrated data model and supporting tools allow a  broader range of users to explore PFAS-related information from different perspectives. By linking heterogeneous datasets across jurisdictions and domains, SAWGraph reduces the efforts required to assemble and integrate relevant data, allowing users to focus on analysis, decision-making, and communication.

The following examples highlight how different user groups with varying levels of technical expertise and decision-making needs can engage with SAWGraph, other types of questions they can ask, and the value derived from its unified, queryable structure.

\vspace{-8pt}
\subsubsection{Informed Decision-Making}
\vspace{-6pt}

Decision support is a central requirement for governments, organizations, and businesses that must set priorities and plan actions despite working with partial or uncertain data. By combining information on locations of economic activity, environmental assets, and public infrastructure, SAWGraph offers configurable interfaces that represent both local and national conditions, providing insight for domains such as public health, environmental regulation, and supply chain management. 
To better assess risks and to direct resources where they will have the greatest impact, practitioners in these areas may investigate questions such as:
\begin{itemize}
    \item Where should new PFAS sampling or interventions be concentrated, given the current evidence?
    \item Which communities or water systems appear most likely to be affected based on nearby contamination and connectivity?
    \item Which untested locations share similar attributes with known contaminated sites?
    \item Where are facilities located that provide specific manufacturing capabilities?
\end{itemize}

Emphasizing decision support rather than merely data collection and organization in this way enables more rapid, targeted, and evidence-driven responses to emerging contamination issues and other organizational or governmental challenges.
That last question can be addressed by querying SAWGraph together with the Supply and Demand Open Knowledge Network (see~\cite{sudokn}).  

\vspace{-8pt}
\subsubsection{Scientific Research and Hypothesis Generation}
\vspace{-6pt}

Researchers and domain scientists can use SAWGraph to explore cross-domain relationships, investigate environmental processes, and identify knowledge gaps. These users require flexible and exploratory access to integrated data, including the ability to trace relationships and examine provenance. SAWGraph supports hypothesis-driven analysis by helping researchers to connect contamination observations with environmental features, infrastructure, and chemical properties, and help investigate questions such as: 

\begin{itemize}
    \item What underlying facilities or environmental features explain observed contamination patterns?
    \item Where do existing data fail to explain observed contamination, indicating potential unknown sources or missing data?
    \item Are there certain chemical fingerprints for specific industries or kinds of facilities based on observed contamination? 
    \item Are there differences in measured contamination across different feature subtypes, e.g. between shallow and deep wells?
    \item Are there differences in crop contamination based on the levels of soil organic carbon?
\end{itemize}

By reducing the overhead of manual data integration, SAWGraph helps these users focus on explanation, comparison, and discovery. 
The last question exemplifies a joint query that taps into other Proto-OKN graphs, such as the Soil Organic Carbon Open Knowledge Network (SOCKG) (see \cite{sockg}) to answer broader cross-domain questions.

\vspace{-8pt}
\subsubsection{Communication, Transparency, and Community Engagement}
\vspace{-6pt}
SAWGraph also supports communication and public-facing use by policymakers, advocacy groups, and community stakeholders by making complex data more accessible and interpretable. These users are typically less interested in complex queries and instead seek to understand and communicate contamination patterns in meaningful and accessible ways. Through map-based interfaces and summarized visual outputs, SAWGraph can directly support more transparent and informed engagement around PFAS contamination:

\begin{itemize}
    \item What does PFAS contamination look like in a particular community, and how should the results be interpreted?
    \item How do PFAS testing coverage and results vary by sample media (water, soil, tissue), specific crops, or communities? 
    \item How does one particular region compare to others (nearby regions or regions with similar industrial activities) in terms of contamination and monitoring?
\end{itemize}

For individual stakeholders, such as farmers, SAWGraph can also support more localized questions, such as how nearby contamination may affect their water, land, crops or other agricultural products.

\vspace{-8pt}
\subsubsection{Predictive Modeling and Advanced Analytics}
\vspace{-6pt}

In addition to direct querying and visualization, SAWGraph provides a foundation for developing diverse predictive and data-driven models for tasks such as:

\begin{itemize}
    \item Predicting contamination risk in untested locations
    \item Identifying likely sources of contamination
    \item Estimating potential impacts on communities and agricultural systems
    \item Predicting how flood events can spread PFAS contamination and possibly trigger cascading infrastructure or service failures
\end{itemize}

The explicit encoding of semantic relationships and contextual information in SAWGraph can serve as structured input for machine learning and statistical models, supporting more interpretable and robust modeling compared to when working with isolated datasets. In this way, the knowledge-graph approach not only supports the presented analytical workflows but also the development of future data-driven tools for PFAS monitoring and management. For example, the last question can draw real-time flood information from the Urban Flooding Open Knowledge Network \cite{Johnson-2022-UFOKN} and infer cascading impacts on utilities and other services \cite{kedrowski-2024}. 

\section{Summary}
\vspace{-8pt}

SAWGraph demonstrates how a knowledge graph approach can bring together fragmented data to study complex, cross-domain problems such as PFAS contamination. Rather than analyzing contamination observations in isolation, SAWGraph organizes the various datasets into a modular, interconnected set of graphs that enable analysis within broader environmental, infrastructural, and societal contexts.
Beyond PFAS applications, the domain graphs containing S2 grid and administrative boundaries, hydrology, industrial facilities, agriculture, and chemical informatics, are highly reusable resources that significantly extend the utility of the broader Proto-OKN ecosystem.

At its core, SAWGraph combines a multi-graph architecture with the use of formal ontologies for rigorous semantic integration and reasoning. Each graph is supported by a domain reference ontology defined in OWL, with dataset-specific ontology extensions preserving the original schema, terminology, and provenance of the source data. This layered design facilitates cross-jurisdictional and cross-theme integration of datasets without loss of meaning, while supporting consistent querying across datasets and domains. 
Formal semantics further enable implicit relationships, such as hierarchical classifications or environmental connections, to be inferred and queried directly. 
The modular design also allows domain graphs to be developed largely independently while maintaining semantic alignment and supporting federated queries across domains. This shifts much of the data integration burden from the user to the system, allowing users to focus on analysis and interpretation rather than data wrangling. 

Another key aspect of SAWGraph is its use of spatial ontologies and the deep integration of spatial reasoning into its multi-graph architecture. All geolocated entities are spatially integrated through precomputed topological links to administrative regions and a discrete global grid \cite{schweikert2025sawgraph}. This extends KnowWhereGraph's topological enrichment approach \cite{stephen2024s2} to a modular multi-graph setting, combining domain-specific graph separation with a shared, precomputed spatial backbone. In doing so, SAWGraph contributes to emerging GeoAI research \cite{Mai-GeoAI-2025} by demonstrating a scalable network-based approach to geospatial knowledge graphs \cite{Zhu-GeoKG-2024}. This approach, including the S2-based spatial integration, has now been adopted more broadly across the Proto-OKN Fabric infrastructure.
It enables consistent spatial linking across otherwise loosely coupled graphs and supports complex queries involving proximity, containment, or hydrological connectivity. As a result, analyses that would traditionally require separate GIS workflows or costly on-the-fly spatial computations \cite{Kefalidis-Geosparql-2023,schweikert2025sawgraph}  can instead be expressed as efficient cross-graph queries.

Finally, by exposing these integrated knowledge resources through federated queries and user-facing analytical tools, SAWGraph makes advanced environmental knowledge graph capabilities accessible to domain experts and decision-makers without requiring expertise in semantic technologies.

\textbf{Lessons Learned. } 
Working on SAWGraph highlighted a few practical lessons about building knowledge graph-based systems. First, investing time in semantic modeling early on pays off, as well-structured ontologies ease data integration, query development, and graph evolution. Modularity also matters: organizing the entire network into theme-specific graphs allows different parts to be developed, extended, and deployed independently, while still working together as a whole. Moreover, some relationships, especially spatial ones, are worth computing ahead of time. Precomputing them makes it possible to run complex, cross-domain queries efficiently at scale.

\textbf{Future Vision. }
SAWGraph continues to evolve along several directions. Ongoing efforts include expanding coverage to additional states and incorporating more federal datasets about contaminant releases, agricultural sampling, agricultural context, and additional chemical informatics knowledge. Data governance is another key focus area, with exploratory efforts to integrate sensitive datasets while addressing privacy concerns, for example through privacy-preserving S2-based spatial representations. Government agency stakeholders continue to play a central role in discussions concerning the platform's long-term sustainability and evolution. Their involvement helps ensure that future development remains aligned with operational needs and decision-making requirements, supporting the continued relevance and utility of the platform.

More broadly, the overall SAWGraph framework can be extended to include other environmental contaminants and address broader cross-domain geospatial challenges. In this way, SAWGraph can continue to evolve as part of a broader, federated environmental data ecosystem within the Proto-OKN.

\begin{acknowledgement}
This work was supported by the National Science Foundation (grant 2333782 ``Proto-OKN Theme 1: Safe Agricultural Products and Water Graph (SAW-Graph): An OKN to Monitor and Trace PFAS and Other Contaminants in the Nation’s Food and Water Systems'') and by the USDA Agricultural Research Service (agreement 58-8030-4-015 ``Finding Solutions to Reduce the Impact of Synthetic Organofluorine Compounds (SOCs) Contamination on Agricultural and Food System'').

We also thank all collaborators from federal and state agencies, especially Maine's Departments of Environmental Protection (DEP) and Agriculture, Conservation and Forestry (DACF), USDA's Agricultural Research Service (ARS), and the Environmental Council of the States (ECOS). This work would not have been possible without all their help.
However, the views expressed in this material are only those of the authors and do not necessarily reflect those of any agency.
\end{acknowledgement}

\bibliographystyle{plainurl}
\bibliography{references}

\end{document}